\documentclass{article}

\usepackage[greek,english]{babel}
\usepackage{authblk}
\usepackage{amsmath,amssymb}
\usepackage{amsthm}
\usepackage{proof}
\usepackage{stmaryrd}
\usepackage{latexsym}
\usepackage{times}
\usepackage{url}
\usepackage{color}
\usepackage{xspace}
\usepackage{tikz}
\usepackage{relsize}
\RequirePackage{txfonts}
\usepackage{microtype}
\usepackage[show]{ed}
\usepackage{lineno}
\usepackage{hyperref}
\usepackage{graphicx}
\usepackage{relsize}
\usepackage{bussproofs}
\usepackage{subcaption}
\usepackage{listings}
\def\Lscr{{\mathcal L}}

\newcommand*\mdelim[3]{%
	\mathopen{}\left#1%
	#3%
	\right#2\mathclose{}%
}
\makeatletter
\newcommand*{\cxs}{%
	\@ifnextchar\i{\cxs@two}{%
		\@ifnextchar\bgroup{\cxs@one}{% % \bgroup is the same as {
}}}
\newcommand*{\cxs@one}[1]{%
	\def\cxs@{#1}%
	\mdelim{\lbrace}{\rbrace}{\ifx\cxs@\empty\mkern 3mu\else #1\fi}%
	\cxs@one@decor%
}
\newcommand*{\cxs@two}[3]{%
	\def\cxs@{#3}%
	\mdelim{\lbrace\strut^{#2}}{\rbrace}{\ifx\cxs@\empty\mkern 3mu\else #3\fi}%
	\cxs@one@decor%
}
\def\cxs@one@decor{%
			\@ifnextchar\dots{\@firstoftwo{\dotsm\cxs@one@decor}}{%
				\cxs}%}}%
}

\def\cx@delete@right#1*{{#1}^{\star}\cx@continuation}
\def\cx@delete@always#1{{#1}^{\ast}\cx@continuation}

\def\cx@delete@star#1*{%
	\@ifnextchar*{\cx@delete@right{#1}}{\cx@delete@always{#1}}%
}

\newcommand*{\@makecontextual}[2]{
	\newcommand*{#1}{%
		\@ifnextchar*{\cx@delete@star{#2}}{%
				#2\cx@continuation}}%
	}
\newcommand*{\cx@continuation}[1][]{_{#1}\cxs}

\@makecontextual{\Ex}{}

\@makecontextual{\Cx}{\Pi}
\@makecontextual{\Dx}{\Delta}
\@makecontextual{\Lx}{\Lambda}
\@makecontextual{\Px}{\Pi}
\@makecontextual{\Lxpr}{\Lambda'}
\@makecontextual{\Rx}{\Gamma}
\@makecontextual{\RxP}{\Gamma^{P}}
\@makecontextual{\Rxs}{\Gamma^*}
\@makecontextual{\Rxpr}{\Gamma'}
\@makecontextual{\Dxb}{\Delta^{\rt{\bot}}}
\@makecontextual{\Dxs}{\Delta^*}
\@makecontextual{\Rxb}{\Gamma^{\rt{\bot}}}
\@makecontextual{\Lxb}{\Lambda^{\rt{\bot}}}
\@makecontextual{\Dxn}{\lf\Delta}
\@makecontextual{\Dxt}{\rt\Delta}
\@makecontextual{\Dxp}{\ct\Delta}
\@makecontextual{\Rxp}{\Pi^{+}}
\@makecontextual{\Rxm}{\Pi^{-}}
\@makecontextual{\Dxm}{\Delta^{-}}
\@makecontextual{\Ox}{\Omega}
\newcommand*{\BR}{%
	\@ifnextchar\i{\br@two}{%
		\@ifnextchar\bgroup{\br@one}{% 
}}}
\newcommand*{\br@one}[1]{%
	\def\br@{#1}%
	\mdelim{\lbrack}{\rbrack}{\ifx\br@\empty\mkern 3mu\else #1\fi}%
}
\newcommand*{\br@two}[3]{%
	\def\br@{#3}%
	\mdelim{\lbrack\strut^{#2}}{\rbrack}{\ifx\br@\empty\mkern 3mu\else #3\fi}%
}

\newcommand*{\@makeoperator}[2]{
	\newcommand*{#1}{%
		\mathrm{#2}\mdelim{(}{)}
	}
}
\@makeoperator{\fm}{et}

\makeatother

\newcommand*{\rt}[1]{#1^\circ}
\newcommand*{\ct}[1]{#1^{\triangledown}}
\newcommand*{\lf}[1]{#1^\bullet}

\newcommand{\C}{\mathsf{C}}

\newcommand{\CL}{\mathsf{CL}}

\newcommand{\cexists}{\exists_{c}}
\newcommand{\cforall}{\forall_{c}}
\newcommand{\cimp}{\rightarrow_c}

\newcommand{\clozenge}{\Diamond_c}

\newcommand{\cvee}{\vee_c}
\newcommand{\cwedge}{\wedge_c}
\newcommand{\cut}{\mathsf{cut}}
\newcommand{\D}{\mathsf{D}}

\newcommand{\ECI}{\mathsf{ECI}}
\newcommand{\EK}{\mathsf{EK}}
\newcommand{\EL}{\mathsf{EL}}

\newcommand{\ginit}{\mathsf{init_i}}

\newcommand{\iequiv}{\leftrightarrow_i}
\newcommand{\iexists}{\exists_{i}}

\newcommand{\iimp}{\rightarrow_i}
\newcommand{\IL}{\mathsf{IL}}
\newcommand{\ilozenge}{\Diamond_i}
\newcommand{\init}{\mathsf{init}}
\newcommand{\ivee}{\vee_i}

\newcommand{\labEK}{\mathsf{labEK}}

\newcommand{\logick}{\textsf{K}}
\newcommand{\logicik}{\textsf{IK}}

\newcommand{\LCE}{\mathsf{LCE}}

\newcommand\LE{\mathsf{LE}}

\newcommand\LEci{\mathsf{LEci}}

\newcommand\LU{\textsf{LU}}

\newcommand\NE{\mathsf{NE}}
\newcommand\NEk{\mathsf{NE_k}}

\newcommand\NEp{\mathsf{NE_p}}

\newcommand\PNE{\mathsf{NES_p}}

\newcommand\ra\rightarrow

\newcommand{\rel}{R}
\newcommand{\relfo}{R}

\newcommand{\seq}{\Rightarrow}
\newcommand{\Seq}[3]{#1\Rightarrow #3;#2}
\newcommand{\Sf}{\mathsf{S4}}

\newcommand{\store}{\mathsf{store}}

\newcommand{\tool}{\textsf{Oikum\'{e}n\={e}}}
\newcommand{\tradm}[2]{[#1]_{#2}}
\newcommand{\tradme}[2]{\left[#1\right]_{#2}^e}

\newcommand{\W}{\mathsf{W}}

\newtheorem{theorem}{Theorem}[section]

\newtheorem{example}[theorem]{Example}

\title{From Ecumenical Proof Theory to Automation: A Tribute to Luiz Carlos Pereira\thanks{Pimentel, Waddington and Barroso-Nascimento Pimentel and Barroso-Nascimento are supported by the Leverhulme Trust grant RPG-2024-196 and
by the European Union's Horizon Europe research and
innovation programme under the Marie Sk\l odowska-Curie Staff Exchanges action,
grant agreement No 101299559 (SemPER). The work of Olarte was partially funded by  the NATO Science for Peace and Security Programme through grant number  G6133 (project SymSafe) and the SGR project PROMUEVA (BPIN 2021000100160) under the supervision of Minciencias Colombia.}}
\author{Elaine Pimentel\thanks{Department of Computer Science, University College London, UK}, Carlos Olarte\thanks{Universit\'{e} Sorbonne Paris Nord, CNRS, Laboratoire d'Informatique de Paris Nord, Villetaneuse, France}\\ Joaquim Waddington\textsuperscript{$\dagger$} and Victor Barroso-Nascimento\textsuperscript{$\dagger$}}

\begin{document}
\maketitle

\begin{abstract} 
This paper develops an ecumenical proof-theoretic framework unifying classical and intuitionistic logics within a single system. Building on Prawitz's 2015 seminal work, we consolidate a decade of work on natural deduction, sequent calculi, pure and harmonic systems, semantics, and Glivenko-type results.

A key contribution is the recovery and formalisation of unpublished work by Krauss, which anticipates modern ecumenical ideas by distinguishing constructive from non-constructive reasoning. We present a unified library including Prawitz-style systems, polarity-based calculi ensuring non-collapse, modal extensions via Kripke semantics, and a comparison with alternative approaches such as Barroso-Nascimento's system $\ECI$.

Finally, we introduce a lightweight ecumenical proof assistant, supporting experimentation with mixed logical systems and connecting proof-theoretic foundations with practical automation.
\end{abstract}

\setcounter{secnumdepth}{3}

\section{Introduction}
%Outline:
%\begin{itemize}
%\item Start with Prawitz's ecumenical agenda. \magenta{Done!}
%\item Stress that ``ecumenism'' can be seen in several works, e.g. Girard's LU~\cite{girard93apal}, the whole agenda of combination of logics~\cite{DBLP:conf/frocos/CerroH96,DBLP:conf/frocos/CaleiroR07,DBLP:journals/sLogica/ToyookaS24}, Dale's systems based on translations and polarities~\cite{DBLP:journals/apal/LiangM11} and Dowek's agenda on theorem provers~\cite{DBLP:conf/fscd/BlanquiDGHT21} \magenta{Dowek done!}
%\item Come back to Prawitz and ``rediscover'' Krauss. 
%\item Present the various ecumenical systems (library): ND, SC, Prawitz with and without classical + intuit. propositions, Krauss original and a l\'{a} Prawitz. \magenta{Done!}
%\item Modal logics.
%\item Prover online, easy to handle and great for students to play with. If possible, first order. If not, propositional testing Peirce's Law.
%\end{itemize}

The first Festschrift for Luiz Carlos Pereira~\cite{Fest-Luiz}, celebrating his 60th birthday in 2015 and edited by Bruno Lopes, Edward Hermann Haeusler, and Wagner de Campos Sanz, is a truly remarkable volume. It brings together an impressive collection of influential contributions that reflect both the breadth and depth of Pereira's impact on logic and proof theory. Among these, Prawitz's seminal paper~\cite{DBLP:journals/Prawitz15} stands out as particularly significant, as it effectively inaugurated what has since become known as the {\em ecumenical agenda}. In that work, Prawitz develops a careful and insightful analysis of the ways in which classical and intuitionistic logic can peacefully coexist, sharing a common proof-theoretic setting without collapsing their distinctive features. This perspective opened up a rich line of research, reshaping how logicians think about the relationships between different logical systems.

Prawitz opens his paper %~\cite{DBLP:journals/Prawitz15} 
with a statement that the authors of the present work, together with Luiz Carlos Pereira, wholeheartedly endorse:
\begin{quote}
``My interest in logic is first of all an interest in deductive reasoning. I see so-called classical first-order predicate logic as an attempted codification of a fragment of inferences occurring in actual deductive practice.''
\end{quote}
This declaration captures a central proof-theoretic insight: the meaning and legitimacy of logical constants are to be sought in their role within inferential practices, rather than in an abstract semantic apparatus detached from reasoning. From this standpoint, logical systems are understood as idealisations of fragments of concrete deductive activity, and their adequacy is measured by how well they articulate and regiment such activity.

Interestingly enough, in the same volume, %as Dag Prawitz's contribution to Luiz Carlos' Festschrift~\cite{Fest-Luiz}, 
Gilles Dowek proposes a unified framework with a similar motivation: to provide a unified account of the relationship between classical and constructive logic. Dowek's work~\cite{DBLP:journals/Dowek16a} is also strongly inspired by Kolmogorov--G\"{o}del--Gentzen translations, where constructive connectives are taken as primitive and classical connectives and quantifiers are defined explicitly in terms of them.

As in Prawitz's system, Dowek's framework features a single notion of provability while still accommodating both classical and constructive reasoning. The difference, however, lies in the methodology: rather than presenting an ecumenical proof system, Dowek defines classical connectives and quantifiers via systematic insertions of double negations, both before and after each (intuitionistic) connective.

%\begin{definition}[Classical connectives and quantifiers] \ 
%\begin{itemize}
%%\item $\top^c = \neg\neg \top$
%%\item $\bot^c = \neg\neg \bot$
%%\item $\neg^c  A= \neg\neg \neg\neg\neg A$
%\item $A\wedge_c B= \neg\neg ((\neg\neg A)\wedge (\neg\neg B))$
%\item $A\vee_c B= \neg\neg ((\neg\neg A)\vee (\neg\neg B))$
%\item $A\cimp B= \neg\neg ((\neg\neg A)\Rightarrow (\neg\neg B))$
%\item $\forall_cx A= \neg\neg \forall x (\neg\neg A))$
%\item $\exists_cx A= \neg\neg \exists x (\neg\neg A))$
%\end{itemize}
%\end{definition}
Then, denoting by $\lVert A\rVert$ the formula obtained from $A$ by replacing each (intuitionistic) connective with its classical counterpart, the following result holds. %, where provability is understood with respect to any proof system for intuitionistic logic.
\begin{theorem}
The sequent $H_1, \ldots, H_n \seq A$ has a classical proof if and only if the sequent $\seq \lVert H_1\rVert \cimp \ldots \cimp \lVert H_n\rVert \cimp \lVert A\rVert$ has a constructive one.
\end{theorem}

Interestingly, an analogous result holds in the ecumenical system of Dag Prawitz. In that setting, however, the translation is not made explicit: classical reasoning is internalised directly at the level of the proof system, rather than obtained via a double-negation-based definition of the classical connectives as in Gilles Dowek's approach\footnote{It should be mentioned that \'{E}milie Grienenberger, Gilles Dowek, and collaborators have further developed and implemented Ecumenical STT, a theory expressed in the logical framework of the $\lambda\Pi$-calculus modulo theory~\cite{DBLP:conf/fscd/BlanquiDGHT21,DBLP:conf/types/Grienenberger22,DBLP:journals/lmcs/BlanquiDGHT23,DBLP:phd/hal/Grienenberger25}. However, type-theoretic systems fall outside the scope of the present work.}.

Dowek ends his paper with the following sentence:
\begin{quote}
``Which mathematical results have a classical formulation that can be proved from the axioms of constructive set theory or constructive type theory, and which require a classical formulation of these axioms and a classical notion of entailment, remains to be investigated.''
\end{quote}

This question lies at the heart of Krauss's work. His unpublished manuscripts~\cite{Krauss-P1,Krauss-P2} were brought to the attention of Luiz Carlos by Per Martin-L\"{o}f, following an informal discussion on Prawitz's ecumenical approach. 

In Part~I, Krauss proposes a formal framework grounded first in minimal logic and then extended to intuitionistic logic, in which all proofs are constructively valid while classical proofs can be incorporated without altering their familiar structure. His aim is not primarily philosophical or proof-theoretical; rather, it is to provide a practical tool that justifies the intuitive reasoning underlying the mathematical arguments developed in Part~II.

According to Krauss:
\begin{quote}
``The basic idea rests on the observation that classical mathematics uses the logical operators
\emph{and}, \emph{or}, \emph{if-then}, \emph{for all}, \emph{there exists}
with two different meanings. One meaning is constructive and is determined by the rules
of intuitionistic logic. The other meaning involves proofs by contradiction and becomes
non-constructive through the elimination of double negation. Such proofs are usually called
indirect. These two meanings can only be separated as long as one abstains from eliminating
double negations. With elimination of double negation the two meanings fuse and the proof
loses its constructive validity.''
\end{quote}
Part of this text is devoted to bringing to the surface Krauss's work and highlighting its relevance for contemporary discussions on the constructive interpretation of classical reasoning. Read through a Prawitzian lens, his ideas anticipate several current concerns: the coexistence of classical and intuitionistic reasoning, the careful control of logical principles, and the central role of proof rules as the primary carriers of meaning.

It should be noticed that the ecumenical stance is far from isolated. Variants of it appear throughout the proof-theoretic and logical landscape. An early and influential example is Jean-Yves Girard's Logic of Unity ($\LU$)~\cite{girard93apal}. Introduced in the early 1990s, $\LU$ is a sophisticated framework designed to bridge the gap between the three major families of logic--classical, intuitionistic, and linear logic. Rather than treating these as competing systems, Girard proposes $\LU$ as a kind of ``unified field theory'' in which all three coexist within a single sequent calculus.

More recently, approaches based on translations, polarities, and focusing--such as those developed by Liang and Miller~\cite{DBLP:journals/apal/LiangM11}--have demonstrated how seemingly divergent logics can be embedded into disciplined sequent-style systems. In a similar spirit, the extensive literature on the combination of logics~\cite{DBLP:conf/frocos/CerroH96,DBLP:conf/frocos/CaleiroR07,DBLP:journals/sLogica/ToyookaS24} develops systematic methods for combining, fusing, or relating logics with distinct expressive and proof-theoretic features.

Under this background, we present a small library of ecumenical systems that makes these ideas concrete. The library includes natural deduction and sequent calculus formulations, Prawitz-style systems featuring both classical and intuitionistic propositions, %Krauss's original systems, 
and Krauss-style systems reformulated \`{a} la Prawitz. Our aim is not to privilege any particular formalism, but rather to make explicit the underlying design choices and to enable direct comparison between systems within a unified framework.

Finally, all of this is supported by a  prover designed to be lightweight, accessible, and genuinely usable by students. Our prover, called $\tool$ and freely available at
\url{https://depot.lipn.univ-paris13.fr/provers/oikumene},  allows users to experiment with different propositional systems, test derivability, and explore the behaviour of principles such as Peirce's Law in a hands-on way. Even at the propositional level, the system already provides a rich environment for experimentation and teaching. This practical component is not an afterthought, but an essential part of our approach: ecumenical proof theory should be something that can be explored, questioned, and learned through direct interaction, rather than remaining confined to meta-theoretical analysis.
%\todo{I've changed a bit and adding the url of the prover}

%
%Against this broader background, returning to Prawitz allows us to ÒrediscoverÓ Krauss's work from a fresh perspective. Krauss's systems can be seen as early attempts to formalise ecumenism proof-theoretically, even if they were not framed in those terms at the time. Read through a Prawitzian lens, they anticipate several contemporary concerns: the coexistence of classical and intuitionistic reasoning, the careful control of logical principles, and the use of proof rules as the primary semantic vehicle.
%
%
%Minimal logics naturally fit into this picture and deserve at least some discussion. They provide a useful baseline, clarifying which inferential commitments are genuinely needed for particular logical principles and which arise only when stronger assumptionsÑclassical or intuitionisticÑare imposed. From an ecumenical point of view, minimal logic often acts as common ground.
%
%

%We observe that the idea of having two conjunctions appears in several works, such as Girard's Constructive Classical Logic~\cite{DBLP:journals/mscs/Girard91}, Liang and Miller's focused systems~\cite{DBLP:journals/apal/LiangM11}, as well as in ecumenical approaches to automated deduction~\cite{DBLP:conf/fscd/BlanquiDGHT21}.

\section{Ecumenical proof systems}
In this section, we construct a library of the ecumenical proof systems that have appeared in the literature. In all the systems that we will present, an ecumenical language $\Lscr$ is adopted, where the subscript $c$ (resp. $i$) is used to indicate classical (resp. intuitionistic) meaning. These subscripts will be omitted whenever formulae or connectives may be understood in either sense.

\subsection{Prawitz original system and its sequent formulation}
We start with the original Prawitz natural deduction system $\NE$, presented in Figure~\ref{fig:NE}. Classical and intuitionistic  n-ary predicate symbols ($P^n_{c}, P^n_{i},\ldots$) co-exist in $\Lscr$ but have different meanings. 
The {\em neutral} logical connectives $\{\bot,\neg,\wedge,\forall\}$ are common for classical and intuitionistic fragments, while $\{\iimp,\ivee,\iexists\}$ and $\{\cimp,\cvee,\cexists\}$ are restricted to {\em intuitionistic} and {\em classical} interpretations, respectively\footnote{In order to avoid clashes of variables we make use of a denumerable set $a, b, \ldots$ of special variables called {\em parameters}, which do not appear quantified.}. Prawitz's main idea is that these different meanings are given by a semantical framework that can be accepted by both parties.

\begin{figure}[hp]
{\sc Intuitionistic and neutral rules}
\begin{prooftree}
\AxiomC{$\Gamma\;[A]$}
\noLine
\UnaryInfC{$\Pi$}
\noLine
\UnaryInfC{$B$}
\RightLabel{$\iimp$-int}
\UnaryInfC{$A \iimp B$}
\DisplayProof
\qquad
\AxiomC{$\Gamma_1$}
\noLine
\UnaryInfC{$\Pi_1$}
\noLine
\UnaryInfC{$A \iimp B$}
\AxiomC{$\Gamma_2$}
\noLine
\UnaryInfC{$\Pi_2$}
\noLine
\UnaryInfC{$A$}
\RightLabel{$\iimp$-elim}
\BinaryInfC{$B$}
\end{prooftree}

\begin{prooftree}
\AxiomC{$\Gamma$}
\noLine
\UnaryInfC{$\Pi$}
\noLine
\UnaryInfC{$A_j$}
\RightLabel{$\ivee^j$-int}
\UnaryInfC{$A_1\ivee A_2$}
\DisplayProof
\qquad
\AxiomC{$\Gamma_1$}
\noLine
\UnaryInfC{$\Pi_1$}
\noLine
\UnaryInfC{$A \ivee B$}
\AxiomC{$\Gamma_2\;[A]$}
\noLine
\UnaryInfC{$\Pi_2$}
\noLine
\UnaryInfC{$C$}
\AxiomC{$\Gamma_3\;[B]$}
\noLine
\UnaryInfC{$\Pi_3$}
\noLine
\UnaryInfC{$C$}
\RightLabel{$\ivee$-elim}
\TrinaryInfC{$C$}
\end{prooftree}

\begin{prooftree}
\AxiomC{$\Gamma_1$}
\noLine
\UnaryInfC{$\Pi_1$}
\noLine
\UnaryInfC{$A$}
\AxiomC{$\Gamma_2$}
\noLine
\UnaryInfC{$\Pi_2$}
\noLine
\UnaryInfC{$B$}
\RightLabel{$\wedge$-int}
\BinaryInfC{$A \wedge B$}
\DisplayProof
\qquad
\AxiomC{$\Gamma$}
\noLine
\UnaryInfC{$\Pi$}
\noLine
\UnaryInfC{$A_1\wedge A_2$}
\RightLabel{$\wedge_j$-elim}
\UnaryInfC{$A_j$}
\end{prooftree}
\begin{prooftree}
\AxiomC{$\Gamma$}
\noLine
\UnaryInfC{$\Pi$}
\noLine
\UnaryInfC{$\bot$}
\RightLabel{$\bot$-elim}
\UnaryInfC{$A$}
\DisplayProof
\qquad
            \AxiomC{$\Gamma\;[A]$}
            \noLine
            \UnaryInfC{$\vdots$}
            \noLine
            \UnaryInfC{$\bot$}
            \RightLabel{$\neg$-int}
            \UnaryInfC{$\neg A$}
\DisplayProof
\qquad            
\AxiomC{$\Gamma_1$}
\noLine
\UnaryInfC{$\Pi_1$}
\noLine
    \UnaryInfC{$A$}
\AxiomC{$\Gamma_2$}
\noLine
\UnaryInfC{$\Pi_2$}
\noLine
    \UnaryInfC{$\neg A$}
             \RightLabel{$\neg$-elim}
            \BinaryInfC{$\bot$}
        \end{prooftree}
        
\begin{prooftree}
\AxiomC{$\Gamma$}
\noLine
\UnaryInfC{$\Pi$}
\noLine
    \UnaryInfC{$A(a)$} 
    \RightLabel{$\exists_i$-int}
    \UnaryInfC{$\exists_i x A(x)$}
    \DisplayProof 
    \qquad
    \AxiomC{$\Gamma_1$}
\noLine
\UnaryInfC{$\Pi_1$}
\noLine
    \UnaryInfC{$\exists_i x A(x)$}
            \AxiomC{$\Gamma_2\;[A(a)]$}
            \noLine
            \UnaryInfC{$\Pi_2$}
            \noLine
            \UnaryInfC{$C$} \RightLabel{$\exists_i$-elim}
            \BinaryInfC{$C$}
\end{prooftree}
\begin{prooftree}
\AxiomC{$\Gamma$}
\noLine
\UnaryInfC{$\Pi$}
\noLine
    \UnaryInfC{$A(a)$} 
    \RightLabel{$\forall$-int}
    \UnaryInfC{$\forall x .A(x)$}
    \DisplayProof
    \qquad
\AxiomC{$\Gamma$}
\noLine
\UnaryInfC{$\Pi$}
\noLine
    \UnaryInfC{$\forall x  A(x)$}
    \RightLabel{$\forall$-elim}
    \UnaryInfC{$A(a)$} 
\end{prooftree}
        
{\sc Classical rules}
        \begin{prooftree}
            \AxiomC{$\Gamma\;[\neg A,\neg B]$}
            \noLine
            \UnaryInfC{$\Pi$}
            \noLine
            \UnaryInfC{$\bot$} 
            \RightLabel{$\cwedge$-int}
            \UnaryInfC{$A \lor_c B$}
\DisplayProof
\qquad            
\AxiomC{$\Gamma_1$}
\noLine
\UnaryInfC{$\Pi_1$}
\noLine
    \UnaryInfC{$A \lor_cB$}
\AxiomC{$\Gamma_2$}
\noLine
\UnaryInfC{$\Pi_2$}
\noLine
    \UnaryInfC{$\neg A$}
\AxiomC{$\Gamma_3$}
\noLine
\UnaryInfC{$\Pi_3$}
\noLine
    \UnaryInfC{$\neg B$}
            \RightLabel{$\cwedge$-elim}
            \TrinaryInfC{$\bot$}         
        \end{prooftree}

        \begin{prooftree}
            \AxiomC{$\Gamma\;[A,\neg B]$}
            \noLine
            \UnaryInfC{$\Pi$}
            \noLine
            \UnaryInfC{$\bot$} 
           \RightLabel{$\cimp$-int}
            \UnaryInfC{$A \to_c B$}
\DisplayProof
\qquad            
\AxiomC{$\Gamma_1$}
\noLine
\UnaryInfC{$\Pi_1$}
\noLine
    \UnaryInfC{$A \to_cB$}
\AxiomC{$\Gamma_2$}
\noLine
\UnaryInfC{$\Pi_2$}
\noLine
    \UnaryInfC{$A$}
\AxiomC{$\Gamma_3$}
\noLine
\UnaryInfC{$\Pi_3$}
\noLine
    \UnaryInfC{$\neg B$}
            \RightLabel{$\cimp$-elim}
            \TrinaryInfC{$\bot$}
 \end{prooftree}
 \begin{prooftree}
            \AxiomC{$\Gamma\;[\forall x  \neg A(x)]$}
            \noLine
            \UnaryInfC{$\Pi$}
            \noLine
            \UnaryInfC{$\bot$} \RightLabel{$\exists_c$-int}
            \UnaryInfC{$\exists_c x A(x) $}
\DisplayProof
\qquad
\AxiomC{$\Gamma_1$}
\noLine
\UnaryInfC{$\Pi_1$}
\noLine
    \UnaryInfC{$\exists_c x A(x)$}
\AxiomC{$\Gamma_2$}
\noLine
\UnaryInfC{$\Pi_2$}
\noLine
    \UnaryInfC{$\forall x \neg A(x)$}
    \RightLabel{$\exists_c$-elim}
         \BinaryInfC{$\bot$}
    \end{prooftree}
       
\caption{Ecumenical natural deduction system $\NE$.  In rules 
$\forall$-int and $\exists_i$-elim, the parameter $a$ is fresh.}\label{fig:NE}
\end{figure}

While meaning-theoretical considerations also played a role, Dag Prawitz's main motivation for presenting $\NE$ was to explore the philosophical and methodological foundations of different logical systems, ultimately arguing for a unified framework capable of accommodating both. 

In~\cite{luiz17}, Pereira and Rodr\'{i}guez shifted the ecumenical agenda toward analysing the proof-theoretical properties of Prawitz's system. They established a normalisation theorem for its propositional fragment $\NEp$ and proved that this fragment is sound and complete with respect to a Kripke-style semantics for the language of $\NEp$. Concerning normalisation, the presence of classical connectives requires the introduction of a new complexity measure, called the {\em ecumenical degree}. Pottinger's strategy~\cite{Pottinger} is then adapted to prove the normalisation theorem for $\NEp$. While soundness with respect to the ecumenical Kripke semantics is obtained using standard techniques, completeness is proved via a translation of ecumenical formulas into intuitionistic propositional logic, showing that derivability in $\NEp$ corresponds to derivability in intuitionistic logic.

In~\cite{DBLP:journals/synthese/PimentelPP21}, the system $\LE$\footnote{The system was called $\LEci$ in~\cite{DBLP:journals/synthese/PimentelPP21}.} (depicted in Figure~\ref{Fig:LE}) was introduced as a sequent calculus presentation of $\NE$, enabling a deeper analysis of the proof-theoretical properties of ecumenical systems. The main motivation for this shift is that sequent calculi are more amenable to systematic investigation using proof-theoretic tools, thereby allowing a more thorough study of the notion of ecumenical entailment. 

In particular, it is shown that ecumenical entailment is intrinsically {\em intuitionistic}, but becomes classical when the succedent is {\em classical}. 
Moreover, using invertibility results, it is shown not only how to obtain ``purer'' systems, with fewer negations introduced in premises (when rules are read bottom-up), but also how to present extensions of the ecumenical sequent system such as multi-conclusion and nested sequent systems. It is further shown that interesting systems arise when these calculi are restricted to specific fragments. 
Finally, $\LE$ has very interesting proof theoretical properties including cut-elimination, together with a (first-order) Kripke semantical interpretation.

\begin{figure}[hp]
{\sc Intuitionistic and neutral rules}
\begin{prooftree}
\AxiomC{$A, B, \Gamma \seq C$}
\RightLabel{$\wedge L$}
\UnaryInfC{$A \wedge B, \Gamma \seq C$}
\DisplayProof
\qquad
\AxiomC{$\Gamma \seq A$}
\AxiomC{$\Gamma \seq B$}
\RightLabel{$\wedge R$}
\BinaryInfC{$ \Gamma \seq A \wedge B$}
\end{prooftree}

\begin{prooftree}
\AxiomC{$A, \Gamma \seq C$}
\AxiomC{$B, \Gamma \seq C$}
\RightLabel{$\vee_i L$}
\BinaryInfC{$A \vee_i B, \Gamma \seq C$}
\DisplayProof
\qquad
\AxiomC{$\Gamma \seq A_j$}
\RightLabel{$\vee_i R_j$}
\UnaryInfC{$\Gamma \seq A_1 \vee_i A_2$}
\end{prooftree}

\begin{prooftree}
\AxiomC{$A \iimp B, \Gamma \seq A$}
\AxiomC{$B, \Gamma \seq C$}
\RightLabel{$\iimp L$}
\BinaryInfC{$\Gamma, A \iimp B \seq C$}
\DisplayProof
\qquad
\AxiomC{$\Gamma, A \seq B$}
\RightLabel{$\iimp R$}
\UnaryInfC{$\Gamma \seq A \iimp B$}
\end{prooftree}

\begin{prooftree}
\AxiomC{$\neg A,\Gamma \seq A$}
\RightLabel{$\neg L$}
\UnaryInfC{$\neg A,\Gamma \seq \bot$}
\DisplayProof
\qquad
\AxiomC{$\Gamma, A \seq \bot$}
\RightLabel{$\neg R$}
\UnaryInfC{$\Gamma \seq \neg A$}
\DisplayProof
\qquad
\AxiomC{}
\RightLabel{$\bot L$}
\UnaryInfC{$\bot,\Gamma \seq A$}
\end{prooftree}

\begin{prooftree}
\AxiomC{$A(a),\forall xA(x),\Gamma \seq C$}
\RightLabel{$\forall L$}
\UnaryInfC{$\forall xA(x),\Gamma \seq C$}
\DisplayProof
\qquad
\AxiomC{$\Gamma \seq A(a)$}
\RightLabel{$\forall R$}
\UnaryInfC{$\Gamma \seq \forall xA(x)$}
\end{prooftree}

\begin{prooftree}
\AxiomC{$A(a),\Gamma \seq C$}
\RightLabel{$\exists_i L$}
\UnaryInfC{$\exists_i xA(x),\Gamma \seq C$}
\DisplayProof
\qquad
\AxiomC{$\Gamma \seq A(a)$}
\RightLabel{$\exists_i R$}
\UnaryInfC{$\Gamma \seq \exists_i xA(x)$}
\end{prooftree}

{\sc Classical rules}

\begin{prooftree}
\AxiomC{$A,\Gamma \seq \bot$}
\AxiomC{$B,\Gamma \seq \bot$}
\RightLabel{$\vee_c L$}
\BinaryInfC{$A \vee_c B,\Gamma \seq \bot$}
\DisplayProof
\qquad
\AxiomC{$\Gamma,\neg A,\neg B \seq \bot$}
\RightLabel{$\vee_c R$}
\UnaryInfC{$\Gamma \seq A \vee_c B$}
\end{prooftree}

\begin{prooftree}
\AxiomC{$A \rightarrow_c B,\Gamma \seq A$}
\AxiomC{$B,\Gamma \seq \bot$}
\RightLabel{$\cimp L$}
\BinaryInfC{$A \rightarrow_c B,\Gamma \seq \bot$}
\DisplayProof
\qquad
\AxiomC{$\Gamma, A,\neg B \seq \bot$}
\RightLabel{$\cimp R$}
\UnaryInfC{$\Gamma \seq A \rightarrow_c B$}
\end{prooftree}

\begin{prooftree}
\AxiomC{$P^n_i,\Gamma \seq \bot$}
\RightLabel{$L_c$}
\UnaryInfC{$P^n_c,\Gamma \seq \bot$}
\DisplayProof
\qquad
\AxiomC{$\Gamma,\neg P^n_i \seq \bot$}
\RightLabel{$R_c$}
\UnaryInfC{$\Gamma \seq P^n_c$}
\end{prooftree}

\begin{prooftree}
\AxiomC{$A(a),\Gamma \seq \bot$}
\RightLabel{$\exists_c L$}
\UnaryInfC{$\exists_c x A(x),\Gamma \seq \bot$}
\DisplayProof
\qquad
\AxiomC{$\Gamma,\forall x \neg A(x) \seq \bot$}
\RightLabel{$\exists_c R$}
\UnaryInfC{$\Gamma \seq \exists_c x A(x)$}
\end{prooftree}

{\sc Initial, cut and structural rules}
        \begin{prooftree}
         \AxiomC{}
            \RightLabel{\scriptsize{$\init$}} 
            \UnaryInfC{$P^n_i,\Gamma \seq P^n_i$}
\DisplayProof
\qquad
            \AxiomC{$\Gamma\seq A$}
            \AxiomC{$A,\Gamma\seq C$}
            \RightLabel{\scriptsize{$\cut$}} 
            \BinaryInfC{$\Gamma\seq C$}  
             \DisplayProof
\qquad
\AxiomC{$\Gamma \seq \bot$}
            \RightLabel{\scriptsize{$\W$}} 
            \UnaryInfC{$\Gamma \seq A$}      
        \end{prooftree}
\caption{Ecumenical sequent system  $\LE$. In rules 
$\forall R,\iexists L,\cexists L$,  the parameter $a$ is fresh; $p$ is atomic.}\label{Fig:LE}
\end{figure}

\subsection{Towards purity}
This unified approach, which accommodates both classical and intuitionistic features within a single system, sheds light not only on the logics themselves but also on their semantic interpretations and on the proof-theoretical properties that arise from combining logical systems.

However, the inference rules in the systems presented in~\cite{DBLP:journals/Prawitz15,DBLP:journals/synthese/PimentelPP21} are not {\em pure}~\cite{Dummett1991-DUMTLB} or {\em separable}~\cite{Murzi2018}, in the sense that the introduction rules for some connectives depend essentially on the presence of negation. In~\cite{DBLP:books/sp/24/PereiraP24}, Pereira and Pimentel proposed an ecumenical system that adapts Girard's mechanism of the {\em stoup} to the natural deduction framework. This makes it possible to define the pure harmonic natural deduction system $\PNE$ for the propositional fragment of Prawitz's ecumenical logic, presented in Figure~\ref{fig:PNE}. %\magenta{EP. Think about the first-order!}

\begin{figure}[p]
{\sc Intuitionistic and neutral Rules}
\begin{prooftree}
\AxiomC{$\Gamma\;[\cdot;A]$}
\noLine
\UnaryInfC{$\Pi$}
\noLine
\UnaryInfC{$\Delta;B$}
\RightLabel{$\to_{i}$-int}
\UnaryInfC{$\Delta;A\to B$}
\DisplayProof
\qquad \qquad
\AxiomC{$\Gamma_1$}
\noLine
\UnaryInfC{$\Pi_1$}
\noLine
\UnaryInfC{$\Delta_{1};A \to_{i} B$}
\AxiomC{$\Gamma_2$}
\noLine
\UnaryInfC{$\Pi_2$}
\noLine
\UnaryInfC{$\Delta_{2};A$}
\RightLabel{$\to_{i}$-elim}
\BinaryInfC{$\Delta_{1},\Delta_{2};B$}
\end{prooftree}

\begin{prooftree}
\AxiomC{$\Gamma$}
\noLine
\UnaryInfC{$\Pi$}
\noLine
\UnaryInfC{$\Delta ;A_i$}
\RightLabel{$\vee_{i}$-int}
\UnaryInfC{$\Delta ;A_1 \vee_{i} A_2$}
\DisplayProof
\qquad \qquad
\AxiomC{$\Gamma_1$}
\noLine
\UnaryInfC{$\Pi_{1}$}
\noLine
\UnaryInfC{$\Delta_{1};A \vee_{i} B$}
\AxiomC{$\Gamma_2\; [\cdot ;A]$}
\noLine
\UnaryInfC{$\Pi_{2}$}
\noLine
\UnaryInfC{$\Delta_{2};\Sigma$}
\AxiomC{$\Gamma_2\;[\cdot ;B]$}
\noLine
\UnaryInfC{$\Pi_{3}$}
\noLine
\UnaryInfC{$\Delta_{3};\Sigma$}
\RightLabel{$\vee_{i}$-elim}
\TrinaryInfC{$\Delta_{1}, \Delta_{2}, \Delta_{3};\Sigma$}
\end{prooftree}

{\sc Classical rules}

\begin{prooftree}
\AxiomC{$\Gamma\;[\cdot ;A]$}
\noLine
\UnaryInfC{$\Pi$}
\noLine
\UnaryInfC{$\Delta ,B;\cdot$}
\RightLabel{$\to_{c}$-int}
\UnaryInfC{$\Delta ;A \to_{c} B$}
\DisplayProof
\qquad \qquad
\AxiomC{$\Gamma_1$}
\noLine
\UnaryInfC{$\Pi_1$}
\noLine
\UnaryInfC{$\Delta_1; A \to_{c} B$}
\AxiomC{$\Gamma_2$}
\noLine
\UnaryInfC{$\Pi_2$}
\noLine
\UnaryInfC{$\Delta_{2};A$}
\AxiomC{$\Gamma_3\;[\cdot;B]$}
\noLine
\UnaryInfC{$\Pi_3$}
\noLine
\UnaryInfC{$\Delta_{3} ;\cdot$}
\RightLabel{$\to_{c}$-elim}
\TrinaryInfC{$\Delta_{1},\Delta_{2},\Delta_{3};\cdot$}
\end{prooftree}

\begin{prooftree}
\AxiomC{$\Gamma$}
\noLine
\UnaryInfC{$\Pi$}
\noLine
\UnaryInfC{$\Delta ,A,B; \cdot $}
\RightLabel{$\vee_{c}$-int}
\UnaryInfC{$\Delta ;A \vee_{c} B$}
\DisplayProof
\qquad \qquad
\AxiomC{$\Gamma_1$}
\noLine
\UnaryInfC{$\Pi_1$}
\noLine
\UnaryInfC{$\Delta_1;A \vee_{c} B$}
\AxiomC{$\Gamma_{2}\;[\cdot ;A]$}
\noLine
\UnaryInfC{$\Pi_2$}
\noLine
\UnaryInfC{$\Delta_{2} ;\cdot$}
\AxiomC{$\Gamma_{3}\;[\cdot ;B]$}
\noLine
\UnaryInfC{$\Pi_3$}
\noLine
\UnaryInfC{$\Delta_{3} ;\cdot$}
\RightLabel{$\vee_{c}$-elim}
\TrinaryInfC{$\Delta_{1},\Delta_{2},\Delta_{3} ; \cdot$}
\end{prooftree}

{\sc Hypothesis formation and structural rules}
\begin{prooftree}
\AxiomC{$\cdot;A$}
\DisplayProof
\qquad 
\AxiomC{$\Gamma$}
\noLine
\UnaryInfC{$\Pi$}
\noLine
\UnaryInfC{$\Delta ;A$}
\RightLabel{$\D$}
\UnaryInfC{$\Delta ,A;\cdot $}
\DisplayProof
\qquad 
\AxiomC{$\Gamma$}
\noLine
\UnaryInfC{$\Pi$}
\noLine
\UnaryInfC{$\Delta ; \cdot$}
\RightLabel{$\W_i$}
\UnaryInfC{$\Delta  ; A$}
\DisplayProof
\qquad 
\AxiomC{$\Gamma$}
\noLine
\UnaryInfC{$\Pi$}
\noLine
\UnaryInfC{$\Delta ; \Sigma$}
\RightLabel{$\W_c$}
\UnaryInfC{$\Delta , A ; \Sigma$}
\DisplayProof
\qquad 
\AxiomC{$\Gamma$}
\noLine
\UnaryInfC{$\Pi$}
\noLine
\UnaryInfC{$\Delta , A,A ; \Sigma$}
\RightLabel{$\C$}
\UnaryInfC{$\Delta , A ; \Sigma$}
\end{prooftree}
\caption{Propositional ecumenical natural deduction system with stoup  $\PNE$.}\label{fig:PNE}
\end{figure}

Let the expression  $\Delta;\Sigma$ denote a {\em stoup with a context}, an extension of natural deduction formulas, where $\Sigma$ is a set containing at most one formula, called the {\em stoup} and  $\Delta$ is its accompanying  context, called {\em alternatives} in~\cite{restall}. Intuitively, the {\em stoup} will carry the intuitionistic and neutral information, while the context accumulates the classical information related to it.  
Structural rules then control the movement of formulae in derivations, as in the following {\em dereliction}  rule

\begin{prooftree}
\AxiomC{$\Gamma$}
\noLine
\UnaryInfC{$\Pi$}
\noLine
\UnaryInfC{$\Delta ;A$}
\RightLabel{$\D$}
\UnaryInfC{$\Delta ,A;\cdot $}
\end{prooftree}

On a bottom-up reading of this rule, a formula $A$ from the classical context can be chosen to be `focused on'. This often enables for a {\em two-phase} proof construction, where the focused formula is systematically decomposed until reaching a leaf or being weakened. In this last case, focusing is lost, allowing for the beginning of a new focused phase.

Regarding sequent systems, it turns out that a naive approach of stoup brings back the collapse, where the ecumenical system becomes purely classical (see Example~\ref{ex:collapse}). 

One way of avoiding such a collapse is by introducing the notion of {\em polarities}. 
As in linear logic~\cite{girard87tcs}, it is possible to polarise formulae~\cite{andreoli92jlc} into {\em positive} and {\em negative} in both classical~\cite{DBLP:journals/mscs/Girard91,DBLP:journals/apal/LiangM11} and intuitionistic~\cite{DBLP:conf/csl/LiangM07} logics, where the application of rules is determined by the polarity of the active formula.

Sequents with stoup have the form 
$\Seq{\Gamma}{\Sigma}{\Delta}$, 
where $\Gamma,\Delta$ are sets of formulae  and $\Sigma$ is the stoup.
Usually, in sequent systems polarities and stoup come together and structural rules control the movement of formulae in derivations, as in the following {\em dereliction} and {\em store} rules
$$
\infer[\D]{\Gamma \seq \Delta,P;\cdot}{\Gamma\seq \Delta;P}\qquad \qquad
\infer[\store]{\Gamma\seq \Delta;N}{\Gamma\seq \Delta,N;\cdot}{}
$$
On a bottom-up reading of these rules, while in $\D$ positive formulae can be chosen to be `focused on', in $\store$ negative formulae are stored in the classical context. Now, in the {\em two-phase} proof construction the focused formula $P$ is systematically decomposed until reaching a leaf or a negative sub-formula $N$. In this last case, focusing is lost and $N$ is stored, allowing for the beginning of a new focused phase.

Finally, in sequent systems combining polarities and stoup the cut rule can assume different forms, depending on the polarity or the placement of the cut-formula (or both). The following are typical examples of positive and negative cut rules.
$$
\infer[\cut_P]{\Gamma_1,\Gamma_2\seq \Delta_1,\Delta_2;\Sigma}{\Gamma_1\seq \Delta_1;P & P,\Gamma_2\seq \Delta_2;\Sigma}\qquad\qquad
\infer[\cut_N]{\Gamma_1,\Gamma_2\seq \Delta_1,\Delta_2;\Sigma}{\Gamma_1\seq \Delta_1,N;\cdot & N,\Gamma_2\seq \Delta_2;\Sigma}
$$

In~\cite{DBLP:journals/logcom/MarinPPS25} we made use of polarities and stoups for proposing  the pure ecumenical first-order sequent system $\LCE$, depicted in Figure~\ref{fig:LCE}. 
%Sequents with a stoup in $\LCE$  are built over $\mathcal{L}$-formulae and have the form $\Gamma\seq\Delta;\Sigma$. 
In $\LCE$, intuitionistic formulae are  {\em positive} and dealt in the stoup, while classical formulae are {\em negative} and their rules are handled by the classical context $\Delta$.

\begin{figure}[p]
{\sc Intuitionistic and neutral rules}
\begin{prooftree}
\AxiomC{$\Gamma, A, B \Rightarrow \Delta; \Pi$}
\RightLabel{$\wedge L$}
\UnaryInfC{$\Gamma, A \wedge B \Rightarrow \Delta; \Pi$}
\DisplayProof
\qquad
\AxiomC{$\Gamma \Rightarrow \Delta; A$}
\AxiomC{$\Gamma \Rightarrow \Delta; B$}
\RightLabel{$\wedge R$}
\BinaryInfC{$\Gamma \Rightarrow \Delta; A \wedge B$}
\end{prooftree}

\begin{prooftree}
\AxiomC{$\Gamma, A \Rightarrow \Delta; \Pi$}
\AxiomC{$\Gamma, B \Rightarrow \Delta; \Pi$}
\RightLabel{$\vee_i L$}
\BinaryInfC{$\Gamma, A \vee_i B \Rightarrow \Delta; \Pi$}
\DisplayProof
\qquad
\AxiomC{$\Gamma \Rightarrow \Delta; A_j$}
\RightLabel{$\vee_i R_j$}
\UnaryInfC{$\Gamma \Rightarrow \Delta; A_1 \vee_i A_2$}
\end{prooftree}

\begin{prooftree}
\AxiomC{$\Gamma, A \iimp B \Rightarrow \Delta; A$}
\AxiomC{$\Gamma, B \Rightarrow \Delta; \Pi$}
\RightLabel{$\iimp L$}
\BinaryInfC{$\Gamma, A \iimp B \Rightarrow \Delta; \Pi$}
\DisplayProof
\qquad
\AxiomC{$\Gamma, A \Rightarrow \Delta; B$}
\RightLabel{$\iimp R$}
\UnaryInfC{$\Gamma \Rightarrow \Delta; A \iimp B$}
\end{prooftree}

\begin{prooftree}
\AxiomC{$\Gamma, A(a) \Rightarrow \Delta; \Pi$}
\RightLabel{$\exists_i L$}
\UnaryInfC{$\Gamma, \exists_i x.A(x) \Rightarrow \Delta; \Pi$}
\DisplayProof
\qquad
\AxiomC{$\Gamma \Rightarrow \Delta; A(a)$}
\RightLabel{$\exists_i R$}
\UnaryInfC{$\Gamma \Rightarrow \Delta; \exists_i x.A(x)$}
\end{prooftree}

\begin{prooftree}
\AxiomC{$\Gamma, \forall x A(x), A(a) \Rightarrow \Delta; \Pi$}
\RightLabel{$\forall L$}
\UnaryInfC{$\Gamma, \forall x A(x) \Rightarrow \Delta; \Pi$}
\DisplayProof
\qquad
\AxiomC{$\Gamma \Rightarrow \Delta; A(a)$}
\RightLabel{$\forall R$}
\UnaryInfC{$\Gamma \Rightarrow \Delta; \forall x A(x)$}
\end{prooftree}

{\sc Classical rules and negation}

\begin{prooftree}
\AxiomC{$\Gamma, A \Rightarrow \Delta; \cdot$}
\AxiomC{$\Gamma, B \Rightarrow \Delta; \cdot$}
\RightLabel{$\vee_c L$}
\BinaryInfC{$\Gamma, A \vee_c B \Rightarrow \Delta; \cdot$}
\DisplayProof
\qquad
\AxiomC{$\Gamma \Rightarrow A, B, \Delta; \cdot$}
\RightLabel{$\vee_c R$}
\UnaryInfC{$\Gamma \Rightarrow A \vee_c B, \Delta; \cdot$}
\end{prooftree}

\begin{prooftree}
\AxiomC{$\Gamma, A \rightarrow_c B \Rightarrow \Delta; A$}
\AxiomC{$\Gamma, B \Rightarrow \Delta; \cdot$}
\RightLabel{$\cimp L$}
\BinaryInfC{$\Gamma, A \rightarrow_c B \Rightarrow \Delta; \cdot$}
\DisplayProof
\qquad
\AxiomC{$\Gamma, A \Rightarrow B, \Delta; \cdot$}
\RightLabel{$\cimp R$}
\UnaryInfC{$\Gamma \Rightarrow A \rightarrow_c B, \Delta; \cdot$}
\end{prooftree}

\begin{prooftree}
\AxiomC{$\Gamma, p_i \Rightarrow \Delta; \cdot$}
\RightLabel{$L_c$}
\UnaryInfC{$\Gamma, p_c \Rightarrow \Delta; \cdot$}
\DisplayProof
\qquad
\AxiomC{$\Gamma \Rightarrow p_i, \Delta; \cdot$}
\RightLabel{$R_c$}
\UnaryInfC{$\Gamma \Rightarrow p_c, \Delta; \cdot$}
\end{prooftree}

\begin{prooftree}
\AxiomC{$\Gamma, A(a) \Rightarrow \Delta; \cdot$}
\RightLabel{$\cexists L$}
\UnaryInfC{$\Gamma, \cexists x. A(x) \Rightarrow \Delta; \cdot$}
\DisplayProof
\qquad
\AxiomC{$\Gamma \Rightarrow A(a),\cexists x. A(x),  \Delta; \cdot$}
\RightLabel{$\cexists R$}
\UnaryInfC{$\Gamma \Rightarrow \cexists x. A(x), \Delta; \cdot$}
\end{prooftree}

\begin{prooftree}
\AxiomC{$\Gamma, \neg A \Rightarrow \Delta; A$}
\RightLabel{$\neg L$}
\UnaryInfC{$\Gamma, \neg A \Rightarrow \Delta; \cdot$}
\DisplayProof
\qquad
\AxiomC{$\Gamma, A \Rightarrow \Delta; \cdot$}
\RightLabel{$\neg R$}
\UnaryInfC{$\Gamma \Rightarrow \neg A, \Delta; \cdot$}
\end{prooftree}

{\sc Initial, decision and structural rules}
\begin{prooftree}
\AxiomC{}
\RightLabel{$\init$}
\UnaryInfC{$\Gamma, p_i \Rightarrow \Delta; p_i$}
\DisplayProof
\qquad
\AxiomC{$\Gamma \Rightarrow P, \Delta; P$}
\RightLabel{$\D$}
\UnaryInfC{$\Gamma \Rightarrow P, \Delta; \cdot$}
\end{prooftree}

\begin{prooftree}
\AxiomC{$\Gamma\Rightarrow N,\Delta; \cdot$}
\RightLabel{$\store$}
\UnaryInfC{$\Gamma\Rightarrow \Delta; N$}
\DisplayProof
\qquad
\AxiomC{$\Gamma \Rightarrow  \Delta; \cdot$}
\RightLabel{$\W$}
\UnaryInfC{$\Gamma \Rightarrow \Delta; A$}
\end{prooftree}

\begin{prooftree}
\AxiomC{$\Gamma \Rightarrow \Delta; P$}
\AxiomC{$P, \Gamma \Rightarrow \Delta; \Pi$}
\RightLabel{$P$-cut}
\BinaryInfC{$\Gamma \Rightarrow \Delta; \Pi$}
\DisplayProof
\qquad
\AxiomC{$\Gamma \Rightarrow \Delta,N; \Pi^*$}
\AxiomC{$N, \Gamma \Rightarrow \Delta; \Pi$}
\RightLabel{$N$-cut}
\BinaryInfC{$\Gamma \Rightarrow \Delta; \Pi$}
\end{prooftree}
\caption{Ecumenical pure system $\LCE$. In rules 
$\forall R$, $\exists_c L$ and $\exists_i L$, $a$ is fresh; $N$ is negative and $P$ is positive; $p$ is atomic; $\Pi^*$ is either empty or some $P\in\Delta$.}\label{fig:LCE}
\end{figure}

\begin{example}\label{ex:collapse}
If the cut rule
$$
\infer[\cut]{\Seq\Gamma\Pi\Delta}
{\Seq\Gamma{\Pi^*}{\Delta,A}&
\Seq{A,\Gamma}\Pi\Delta}
$$
was admissible in $\LCE$ for an arbitrary formula $A$, then $\Seq\cdot{A\ivee \neg A}\cdot$ would have the proof
$$
\infer[\cut]{\Seq\cdot{A\ivee \neg A}\cdot}
{\infer[\D]{\Seq\cdot\cdot{A\ivee \neg A}}
{\infer[\ivee]{\Seq\cdot{A\ivee \neg A}{A\ivee \neg A}}
{\infer[\store]{\Seq\cdot{\neg A}{A\ivee \neg A}}
{\infer[\neg R]{\Seq\cdot\cdot{\neg A,A\ivee \neg A}}
{\infer[\D]{\Seq{A}\cdot{A\ivee \neg A}}
{\infer[\ivee]{\Seq{A}{A\ivee \neg A}{A\ivee \neg A}}
{\infer[\ginit]{\Seq{A}{A}{A\ivee \neg A}}{}}}}}}&
\infer[\ginit]{\Seq{A\ivee \neg A,\Gamma}{A\ivee \neg A}\cdot}{}}}
$$
hence collapsing the ecumenical system to its classical fragment.
\end{example}

\subsection{Krauss's ecumenical system $\NEk$}
In the unpublished notes~\cite{Krauss-P1,Krauss-P2}, Peter Krauss introduced--so far as we are aware--the first ecumenical system, which we denote by $\NEk$. In addition to Prawitz's rules for the intuitionistic connectives, together with classical disjunction, implication, and the existential quantifier, Krauss's system also includes rules for a classical conjunction $\wedge_{c}$ and a classical universal quantifier $\forall_{c}$, while retaining negation and $\bot$ as the only neutral operators. The rules governing these operators are shown in Figure~\ref{Fig:NEk}\footnote{In the report, there are also clauses for equality $\approx$, which we will not present. Krauss uses the symbols $\&,$
\tikzset{every picture/.style={line width=0.75pt}} %set default line width to 0.75pt        
\begin{tikzpicture}[x=0.4pt,y=0.4pt,yscale=-1,xscale=1]
%Straight Lines [id:da1207472996118133] 
\draw    (100,110) -- (90.89,91.79) ;
\draw [shift={(90,90)}, rotate = 63.43] [color={rgb, 255:red, 0; green, 0; blue, 0 }  ][line width=0.75]    (10.93,-3.29) .. controls (6.95,-1.4) and (3.31,-0.3) .. (0,0) .. controls (3.31,0.3) and (6.95,1.4) .. (10.93,3.29)   ;
%Straight Lines [id:da11675171110421001] 
\draw    (100,110) -- (109.11,91.79) ;
\draw [shift={(110,90)}, rotate = 116.57] [color={rgb, 255:red, 0; green, 0; blue, 0 }  ][line width=0.75]    (10.93,-3.29) .. controls (6.95,-1.4) and (3.31,-0.3) .. (0,0) .. controls (3.31,0.3) and (6.95,1.4) .. (10.93,3.29)   ;
\end{tikzpicture}
%\kiimp
$,\Longrightarrow, \forall,\exists$ for the intuitionistic operators of conjunction, disjunction, implication universal and existential quantifiers, and $\land,\vee, \to,$ %\longrightarrow,$ 
$\bigwedge,\bigvee$ for the classical ones.}.

%Krauss's central idea was to employ first-order logical operators with two distinct interpretations: constructive and non-constructive. This approach makes explicit where classical reasoning is required and clarifies the consequences of using classical steps in a derivation. In contrast, Prawitz~\cite{DBLP:journals/Prawitz15} proposed an ecumenical system in which conjunction, negation, and the universal quantifier are treated as neutral connectives, shared equally by intuitionistic and classical logicians.

Krauss observes that classical conjunction is not idempotent; that is, from a proof of $A \wedge_c A$ one cannot derive $A$. More generally, classical conjunction does not satisfy the property of \emph{projection}. In fact, from a proof of $A \wedge_c B$ one can only derive, say, $\neg\neg A$, which for a classical mathematician entails $A$, but not in the ecumenical setting. He claims, however, that the classical mathematician hardly ever uses classical conjunction\footnote{We observe that the idea of having two conjunctions appears in several works, such as Girard's Constructive Classical Logic~\cite{girard93apal}, Liang and Miller's focused systems~\cite{DBLP:journals/apal/LiangM11}, as well as in ecumenical approaches to automated deduction~\cite{DBLP:journals/lmcs/BlanquiDGHT23}.}.

At the level of first-order logic, the two systems also differ in expressivity. For instance, in Prawitz's system we have $\neg \forall x A(x) \not\vdash \exists x \neg A(x)$, whereas in Krauss's system an explicit classical universal quantifier $\forall_c$ is available, and $\neg \forall_{c} x A(x) \vdash \exists_{c} x \neg A(x)$ can be easily proved:

\begin{prooftree}
\AxiomC{$[\exists_{i} x\neg A(x)]^{2}$}
\AxiomC{$[\neg A(a)]^{1}$}
\AxiomC{$[\forall_{i} x \neg \neg A(x)]^{3}$}
\UnaryInfC{$\neg \neg A(a)$}
\BinaryInfC{$\bot$}
\RightLabel{$1$}
\BinaryInfC{$\bot$}
\RightLabel{$2$}
\UnaryInfC{$\neg(\exists_{i} x\neg A(x))$}
\UnaryInfC{$\forall_{c} xA(x)$}
\AxiomC{$\neg \forall_{c} x A(x)$}
\BinaryInfC{$\bot$}
\RightLabel{$3$}
\UnaryInfC{$\exists_{c} x\neg A(x)$}
\end{prooftree}

Krauss's aim was not merely proof-theoretic. His system was intended as a framework for formalising ordinary mathematical practice, where constructive and classical arguments are often intertwined. By making classical reasoning explicit, $\NEk$ allows one to track precisely where non-constructive principles are used, thereby offering a finer analysis of the computational and epistemic content of mathematical proofs.

\begin{figure*}[htp]
%\pagenumbering{gobble}
    \centering
%    \scriptsize  % makes all proof trees smaller
    \setlength{\tabcolsep}{3pt}
    \renewcommand{\arraystretch}{0.8}
    % ===========================
    % (1) N2Int
    % ===========================
    \begin{subfigure}[t]{1\textwidth}
        \centering
%        \vspace{-0.8em}
%     {\sc Classical rules}
%\begin{prooftree}
%\AxiomC{$\Gamma$}
%\noLine
%\UnaryInfC{$\Pi$}
%\noLine
%\UnaryInfC{$\neg ( \neg A \land_i\neg B)$} 
%\RightLabel{$\vee_{c}$-int}
%\UnaryInfC{$A \lor_c B$}
%   \DisplayProof
%    \qquad
%            \AxiomC{$\Gamma_1$}
%\noLine
%\UnaryInfC{$\Pi_1$}
%\noLine
%\UnaryInfC{$A \lor_cB$}
%            \AxiomC{$\Gamma_2\;[A]$}
%            \noLine
%            \UnaryInfC{$\Pi_2$}
%            \noLine
%            \UnaryInfC{$C$}     
%            \AxiomC{$\Gamma_3\;[B]$}
%            \noLine
%            \UnaryInfC{$\Pi_3$}
%            \noLine
%            \UnaryInfC{$C$}
%            \RightLabel{$\vee_{c}$-elim}
%            \TrinaryInfC{$\neg \neg C$}      
%        \end{prooftree}
%
%        \begin{prooftree}
%            \AxiomC{$\Gamma$}
%\noLine
%\UnaryInfC{$\Pi$}
%\noLine
%\UnaryInfC{$\neg ( A \land_i \neg B)$} 
%\RightLabel{$\to_{c}$-int}
%            \UnaryInfC{$A \to_c B$}
%     \DisplayProof
%    \qquad            
%    \AxiomC{$\Gamma_1$}
%\noLine
%\UnaryInfC{$\Pi_1$}
%\noLine
%\UnaryInfC{$A$}
%            \AxiomC{$\Gamma_2$}
%\noLine
%\UnaryInfC{$\Pi_2$}
%\noLine
%\UnaryInfC{$A \to_cB$}
%\RightLabel{$\to_{c}$-elim}
%            \BinaryInfC{$\neg \neg B$}
%        \end{prooftree}
        
        \begin{prooftree}
           \AxiomC{$\Gamma$}
\noLine
\UnaryInfC{$\Pi$}
\noLine
\UnaryInfC{$\neg (\neg A \lor_i \neg B)$}
\RightLabel{$\wedge_{c}$-int}
            \UnaryInfC{$A \land_c B$}
   \DisplayProof
    \qquad
         \AxiomC{$\Gamma$}
\noLine
\UnaryInfC{$\Pi$}
\noLine
\UnaryInfC{$A_1 \land_c A_2$} 
\RightLabel{$\wedge_{c}$-elim}
         \UnaryInfC{$\neg \neg A_j$}
    \end{prooftree}

        \begin{prooftree}
            \AxiomC{$\Gamma$}
\noLine
\UnaryInfC{$\Pi$}
\noLine
\UnaryInfC{$\neg \iexists x \neg P(x)$}
\RightLabel{$\cforall$-int}
            \UnaryInfC{$\cforall x P(x) $}
   \DisplayProof
    \qquad
         \AxiomC{$\Gamma$}
\noLine
\UnaryInfC{$\Pi$}
\noLine
\UnaryInfC{$\cforall x P(x)$}
\RightLabel{$\cforall$-elim}
         \UnaryInfC{$\neg \neg P(a)$}
    \end{prooftree}

%        \begin{prooftree}
%            \AxiomC{$\Gamma$}
%\noLine
%\UnaryInfC{$\Pi$}
%\noLine
%\UnaryInfC{$\neg \iforall x \neg P(x)$}
%\RightLabel{$\cexists$-int}
%            \UnaryInfC{$\cexists x P(x) $}
%          \DisplayProof
%    \qquad
%         \AxiomC{$\Gamma_1$}
%\noLine
%\UnaryInfC{$\Pi_1$}
%\noLine
%\UnaryInfC{$\cexists x P(x)$}
%         \AxiomC{$\Gamma_2\;[P(a)]$}
%         \noLine
%         \UnaryInfC{$\Pi_2$}
%         \noLine
%         \UnaryInfC{$C$}
%         \RightLabel{$\cexists$-elim}
%         \BinaryInfC{$\neg \neg C$}
%    \end{prooftree}   
         \caption{Ecumenical system  $\NEk$. In rule 
$\cforall$-elim,  $a$ is fresh.}\label{Fig:NEk}
    \end{subfigure}
    \hfill
    \\
    % ===========================
    % (2) BPR
    % ===========================
    \begin{subfigure}[t]{1\textwidth}
        \centering
        \bigskip
        
        \begin{prooftree}
\AxiomC{$\Gamma\; [\neg A^{i}]$}
\noLine
\UnaryInfC{$\Pi$}
\noLine
\UnaryInfC{$\bot$}
\RightLabel{$I_{C}$}
\UnaryInfC{$A^{c}$}
%\qquad
\DisplayProof
\qquad
\AxiomC{$\Gamma_1$}
\noLine
\UnaryInfC{$\Pi_1$}
\noLine
\UnaryInfC{$A^{c}$}
\AxiomC{$\Gamma_2$}
\noLine
\UnaryInfC{$\Pi_2$}
\noLine
\UnaryInfC{$\neg A^{i}$}
\RightLabel{$E_{C}$}
\BinaryInfC{$\bot$}
\end{prooftree}

       \caption{System $\ECI$}
        \label{fig:ECI}
    \end{subfigure}

    % ===========================
    % Global caption
    % ===========================
    \caption{Krauss's system $\NEk$ and Barroso-Nascimento's system $\ECI$}
    \label{fig:SystemsKBN}
\end{figure*}

\subsection{Barroso-Nascimento's ecumenical system $\ECI$}
Victor Barroso-Nascimento introduced, in his master thesis, another ecumenical system, the system  $\ECI$. The main idea is: 

\begin{quote}
   ``[$\ldots$] the generalist approach consists of adding general rules which allow the introduction of ecumenical versions of any formula. Thus, instead of directly defining assertion conditions for specific ecumenical connectives, the generalist approach aims to define assertion conditions for ecumenical formulas in general, so as we can introduce the remaining ecumenical operators as special cases of the general rule''~\cite[pg. 38, translated from the original in Portuguese]{Barroso-Nascimento}.
\end{quote}

Instead of the ecumenical operators of Prawitz's ``inferentialist" approach, $\ECI$ has only the intuitionistic/neutral operators and ecumenical {\em formulas}, $A^{i}$ 
and $A^{c}$. The system $\ECI$ is obtained from Prawitz's natural deduction system for intuitionistic logic by adding the rules in Figure~\ref{fig:ECI}

%\begin{center}
%\textit{\Large{The new rules}}
%\end{center}

In $\ECI$, a formula whose derivation depends on an application of classical reasoning is said to have a {\em classical nature}.
This shows that the system $\ECI$ can support, in a precise way, Krauss's insight~\cite{Krauss-P1} that an ecumenical perspective helps us identify where classical reasoning is genuinely needed (and, importantly, that we need not adopt classical reasoning everywhere or at all times). It also enables us to make explicit the consequences of invoking classical principles within a given derivation. 

In recent joint work with Pereira~\cite{pereira2026glivenkostheoremsecumenicalperspective}, we revisited Glivenko's theorems--foundational results connecting classical and intuitionistic logic--from an ecumenical perspective, considering the systems of Prawitz, Krauss, and Barroso-Nascimento as case studies. One important distinguishing feature is that, even though the systems are essentially equivalent when propositional logic is concerned, they differ significantly in their treatment of universal quantification. While Prawitz regards the universal quantifier as a neutral connective, Krauss and Barroso-Nascimento propose provably non-equivalent definitions of classic universal quantification.

\section{Ecumenical modalities and translations}

In a series of works~\cite{DBLP:conf/dali/MarinPPS20,DBLP:conf/wollic/MarinPPS21,DBLP:conf/calco/PimentelP23,DBLP:journals/logcom/MarinPPS25}  the ecumenical discussion has been lifted to modal logics, presenting an extension of $\LEci$ with the alethic modalities of {\em necessity} and {\em possibility}. This proposal for ecumenical modal logics comes in the light of Simpson's meta-logical interpretation of modalities~\cite{Sim94} by embedding the expected semantical behavior of the modal operator into ecumenical first-order logic. This resulted in a labelled ecumenical modal system, amenable for modal extensions. 

Formally, the language of \emph{(propositional, normal) modal formulae} consists of the propositional fragment of the classical language enhanced with the unary \emph{modal operators} $\square$ and $\Diamond$ concerning necessity and possibility, respectively~\cite{blackburn_rijke_venema_2001}. 
Given a variable $x$, we recall the standard translation $\tradm{\cdot}{x}$ from modal formulae into first-order formulae with at most one free variable, $x$, as follows: if $p$ is atomic, then 
$\tradm{p}{x}=p(x)$; $\tradm{\bot}{x}=\bot$;  for any binary connective $\star$, $\tradm{A\star B}{x}=\tradm{A}{x}\star \tradm{B}{x}$; for the modal connectives
\begin{center}
	\begin{tabular}{lclc@{\quad}lcl}
		$\tradm{\square A}{x}$ & = & $\forall y ( \relfo(x,y) \rightarrow \tradm{A}{y})$ & &
		$\tradm{\Diamond A}{x}$ & = & $\exists y (\relfo(x,y) \wedge \tradm{A}{y})$
		\\
	\end{tabular}
\end{center}
where $\rel(x,y)$ is a binary predicate. 
$\rel(x,y)$ then represents the \emph{accessibility relation} $R$ in a Kripke frame. 

A (object-)modal logic OL is then characterised by the respective interpretation of the modal model in the meta-theory ML (called {\em meta-logical characterisation}~\cite{Sim94}) as follows

$$
\vdash_{OL} A \quad\mbox{ iff } \quad \vdash_{ML} \forall x \tradm{A}{x}
$$
Hence, if ML is classical logic ($\CL$), the former definition characterises the classical modal logic $\logick$~\cite{blackburn_rijke_venema_2001}, while if it is intuitionistic logic ($\IL$), then it characterises the intuitionistic modal logic $\logicik$~\cite{Sim94}. 
In~\cite{DBLP:conf/dali/MarinPPS20}, we adopted $\EL$ as the meta-theory, hence characterising the {ecumenical modal logic} $\EK$. 

The ecumenical  translation $\tradme{\cdot}{x}$ from propositional ecumenical formulae into $\LEci$ is defined in the same way as the modal translation $\tradm{\cdot}{x}$.
For the case of modal connectives, the interpretation of ecumenical consequence should be essentially {\em intuitionistic}. 
This implies that the box modality is a  {\em neutral connective}. The diamond, on the other hand, has two possible interpretations: classical and intuitionistic, since its leading connective is an existential quantifier. Hence we should have the ecumenical modalities: $\square, \ilozenge, \clozenge$, determined by the translations
\begin{center}
	\begin{tabular}{lclc@{\qquad}lcl}
	$\tradme{\square A}{x}$ & = & $\forall y ( \relfo(x,y) \iimp \tradme{A}{y})$\\
		$\tradme{\ilozenge A}{x}$ & = & $\iexists y (\relfo(x,y) \wedge \tradme{A}{y})$ & &
		$\tradme{\clozenge A}{x}$ & = & $\cexists y (\relfo(x,y) \wedge \tradme{A}{y})$
		\\
	\end{tabular}
\end{center}
%Some very interesting observations are that, as in the case of $\LEci$, the classical diamond can be defined using neutral connectives: $\clozenge A\iequiv \neg\square\neg A$.
%On the other hand, $\square$ and $\ilozenge$ are not inter-definable.
%Finally, if $A$ is classical, then
%$\square A\iequiv \neg\clozenge\neg A$. 
%This means that, when restricted to the classical fragment, $\square$ and $\clozenge$ are duals. 
%And this reflects well the ecumenical nature of the defined modalities. 
Setting $\mathcal{L}_\mathcal{M}$ as the ecumenical modal language (that is, built from $\mathcal{L}$ with ecumenical modalities),
the translation above naturally induces the labelled language
 $\Lscr_\Lscr$ of \emph{labelled modal formulae}, determined by 
 \emph{labelled formulae} of the form $x:A$ with $A\in\mathcal{L}_\mathcal{M}$ and \emph{relational atoms} of the form $x \rel y$, where $x, y$ range over a set of variables.

% We illustrate the system with the rules for the classical diamond
%$$
%\infer[\clozenge L]{x:\clozenge A,\Gamma \vdash x:\bot}{xRy,  y: A,\Gamma \vdash x:\bot}
%\qquad 
%\infer[\clozenge R]{\Gamma \vdash x:\clozenge A}{x:\Box\neg A,\Gamma \vdash x:\bot}
%$$
%Observe that the $\clozenge R$ rule is not pure, since the premise depends on $\neg$ and $\Box$. Note also that doing proof search in a system containing these rules actually corresponds to moving bottom-up on a Kripke structure: assuming $\clozenge A$ in the world $x$ is equivalent to creating a fresh world $y$ related to $x$ and assuming $A$ in the world $y$ (rule $\clozenge L$).

In~\cite{DBLP:conf/dali/MarinPPS20} we proposed a non-pure labelled calculus for ecumenical modal logic. In~\cite{DBLP:journals/logcom/MarinPPS25} we achieved purity, as expected, by using polarities and sequents with stoup. 
\emph{Labelled sequents with stoup}
have the form $\Gamma \seq \Delta; x:A$, where $\Gamma$ is a multiset containing labelled modal formulae and relational atoms, and $\Delta$ is a multiset containing labelled modal formulae. The notion of polarities can be lifted from $\LCE$ to modalities smoothly, both for labelled and non-labelled calculi. In the former, relational atoms are not polarizable.

In Figure~\ref{fig:labEK} we present the pure, labelled ecumenical modal system $\labEK$~\cite{DBLP:journals/logcom/MarinPPS25}. 
Observe that
$$\vdash_{\labEK}x:\clozenge A\iequiv x:\neg\square\neg A
$$
On the other hand, $\square$ and $\ilozenge$ are not inter-definable.
However, if $A_c$ is  classical, then
$$
\vdash_{\labEK}x:\square A_c\iequiv x:\neg\clozenge\neg A_c
$$
This means that, when restricted to the classical fragment, $\square$ and $\clozenge$ are duals. 
This reflects well the ecumenical nature of the defined modalities. 

\begin{figure}[htp]
{\sc Intuitionistic and neutral Rules}
$$
\infer[{\wedge L}]{\Seq{\Gamma, x:A \wedge B}{ \Pi} {\Delta}}{\Seq{\Gamma,
x:A, x:B}{ \Pi}{\Delta}} 
\quad
\infer[{\wedge R}]{\Seq{\Gamma}
{x:A \wedge B}{\Delta}}{\deduce{\Seq{\Gamma} {x:A}{\Delta}}{} &\deduce{\Seq{\Gamma}{x:B}{\Delta}}{}} 
$$
$$
\infer[{\vee_i L}]{\Seq{\Gamma, x:A \vee_i B}{ \Pi}{\Delta}
}{\deduce{\Seq{\Gamma, x:A}{ \Pi}{\Delta}}{} &\deduce{\Seq{\Gamma,x:B}{\Pi}{\Delta}}{}} 
\quad
\infer[{\vee_i R_j}]{\Seq{\Gamma}{ x:A_1\vee_i A_2}{\Delta}}{\Seq{\Gamma}{ x:A_j}{\Delta}} 
$$
$$
\infer[{\iimp L}]{\Seq{\Gamma, x:A\iimp B}{
\Pi}{\Delta}}
{\Seq{\Gamma, x:A\iimp B}{ x:A}{\Delta} & \Seq{\Gamma , x:B} 
{\Pi}\Delta} 
\quad
\infer[{\iimp R}]{\Seq{\Gamma}
{x:A\iimp B}{\Delta}}{\Seq{\Gamma,x:A}{x:B}{\Delta}}
$$
$$
\infer[{\neg L}]{\Seq{\Gamma,x:\neg A}{\cdot}{\Delta}
}{\Seq{\Gamma, x:\neg A}{  x:A}{\Delta}}
\quad
\infer[{\neg R}]{\Seq{\Gamma} 
{x:\neg A}{\Delta}}{\Seq{\Gamma,x:A}{\cdot}{\Delta}}
$$
{\sc Classical Rules}
$$
\infer[\cimp L]{\Seq{\Gamma, x:A \rightarrow_c B}{\cdot}{\Delta} }{\Seq{\Gamma, x:A \rightarrow_c B}{x:A}{\Delta}&\Seq{\Gamma, x: B}{\cdot}{\Delta}}
\quad
\infer[\cimp R]{\Seq{\Gamma} {\cdot}{ x:A\rightarrow_c B,\Delta}}{\Seq{\Gamma, x:A}{  \cdot}{x:B,\Delta}} 
$$
$$
\infer[\vee_cL]{\Seq{\Gamma,  x: A \vee_c B}{\cdot}{\Delta}}{\Seq{\Gamma,x:A}{ \cdot}{\Delta} & \Seq{\Gamma,x:B}{ \cdot}{\Delta}} 
\quad
\infer[\vee_cR]{\Seq{\Gamma}{\cdot}{x:A \vee_c B, \Delta}}{\Seq{\Gamma}{ \cdot}{x:A,x:B,\Delta}}
$$
$$
\infer[L_c]{\Seq{\Gamma, x:p_c}{\cdot}{\Delta}}{\Seq{\Gamma,x:p_i}{ \cdot}{\Delta}}
\quad
\infer[R_c]{\Seq{\Gamma}{\cdot}{x:p_c,\Delta}}{\Seq{\Gamma}{ \cdot}{x:p_i,\Delta}} 
$$
{\sc Modal rules}
$$
	\infer[\square L]{\Seq{xRy, x:\Box A,\Gamma}{\Pi}{\Delta}}{\Seq{xRy,y:A,x:\Box A,\Gamma}{\Pi}{\Delta}}
	\quad
	\infer[\square R]{\Seq{\Gamma}{x:\Box A}{\Delta}}{\Seq{xRy, \Gamma}{y:A}{\Delta}}
	\quad
	\infer[\ilozenge L]{\Seq{x:\ilozenge A,\Gamma}{\Pi}{\Delta}}{\Seq{xRy,  y: A,\Gamma}{\Pi}{\Delta}}
	$$
	$$
	\infer[\ilozenge R]{\Seq{xRy, \Gamma}{x:\ilozenge A}{\Delta}}{\Seq{xRy,\Gamma}{y:A}{\Delta}}
	\quad
	\infer[\clozenge L]{\Seq{x:\clozenge A,\Gamma}{\cdot}{\Delta} }{\Seq{xRy,  y: A,\Gamma}{\cdot}{\Delta}}
	\quad
	\infer[\clozenge R]{\Seq{xRy,\Gamma}{\cdot}{x:\clozenge A,\Delta}}{\Seq{xRy,\Gamma}{\cdot}{y:A,x:\clozenge A,\Delta}}
	$$
{\sc Initial, Decision and Structural Rules}
$$
\infer[\init_i]{\Seq{\Gamma,x:A}{x:A}{\Delta}}{} 
\qquad
\infer[\init_c]{\Seq{\Gamma,x:A}{\Pi}{x:A,\Delta}}{} 
$$
$$
\infer[\D]{\Seq{\Gamma}{ \cdot}{x:P,\Delta}}{\Seq{\Gamma}{ x:P}{x:P,\Delta}} 
\qquad
\infer[\store]{\Seq{\Gamma}{x:N}{\Delta}}{\Seq{\Gamma}{ \cdot}{x:N,\Delta}}
\qquad
\infer[\W]{\Seq{\Gamma}{x:A}{\Delta}}{\Seq{\Gamma}{ \cdot}{\Delta}} 
$$
{\sc Cut Rules}
$$
\begin{array}{c@{\qquad}c}
\infer[\cut_P]{\Seq{\Gamma}{ \Pi}{\Delta}}{\Seq{\Gamma}{x:P}{\Delta} & \Seq{x:P,\Gamma}{ \Pi}{\Delta}} 
&
\infer[\cut_N]{\Seq{\Gamma}{ \Pi}{\Delta}}{\Seq{\Gamma}{ \Pi^*}{\Delta, x:N} & \Seq{x:N,\Gamma}{ \Pi}{\Delta}} 
\end{array}
$$\caption{Ecumenical pure modal labelled system $\labEK$. In rules $\square R,\ilozenge L, \clozenge L$,  the eigenvariable $y$ does not occur free in any formula of the conclusion; $N$ is negative and $P$ is positive; $p$ is atomic; $\Pi^*$ is either empty or some $z:P\in\Delta$.}\label{fig:labEK}
\end{figure}

\subsection{Combining intuitionistic and modal logics}
In~\cite{il-s4}, Cristina Sernadas and Jo\~{a}o Rasga introduce a non-collapsing combination of intuitionistic logic and modal logic~$\Sf$. The aim is to integrate both systems in a way that preserves their distinct inferential behaviours, avoiding the usual collapse of intuitionistic reasoning into classical/modal reasoning.

The combined language is carefully designed to maintain this separation. The two logics share the connectives $\bot$, $\wedge$, and $\vee$, while keeping distinct forms of implication: the intuitionistic implication $(\supset_i)$ and the modal/classical implication $(\supset_s)$, together with the modal operator $\Box_s$.

A Gentzen-style sequent calculus, $\mathsf{G_{J \sqcup \Sf}}$ (see Figure~\ref{fig:sr}), is introduced for this language. This system enjoys several key properties: it is a conservative extension of both intuitionistic logic and $\Sf$, ensuring that neither fragment collapses into the other; it admits cut elimination; and it is sound and complete with respect to a Kripke semantics based on $\Sf$-frames.

It is important to stress that $\mathsf{G}_{J \sqcup \Sf}$ is not obtained by a simple fusion of $\IL$ and $\Sf$. In particular, the intuitionistic implication $\supset_i$ is mediated through the modal structure, being tied to $\Box_s$ and $\supset_s$. This reflects a G\"{o}del-style embedding of intuitionistic logic into modal logic, which plays a central role in maintaining the non-collapsing nature of the combination.

\begin{figure}[ht]
{\sc Propositional Rules}

% Conjunction
\begin{prooftree}
\AxiomC{$A, B, \Gamma \seq \Delta$}
\RightLabel{$\land L$}
\UnaryInfC{$A \land B, \Gamma \seq \Delta$}
 \DisplayProof
    \qquad
\AxiomC{$\Gamma \seq \Delta, A$}
\AxiomC{$\Gamma \seq \Delta, B$}
\RightLabel{$\land L$}
\BinaryInfC{$\Gamma \seq \Delta, A \land B$}
\end{prooftree}

% Disjunction
\begin{prooftree}
\AxiomC{$A, \Gamma \seq \Delta$}
\AxiomC{$B, \Gamma \seq \Delta$}
\RightLabel{$\lor L$}
\BinaryInfC{$A \lor B, \Gamma \seq \Delta$}
 \DisplayProof
    \qquad
\AxiomC{$\Gamma \seq \Delta, A, B$}
\RightLabel{$\lor R$}
\UnaryInfC{$\Gamma \seq \Delta, A \lor B$}
\end{prooftree}

% Classical implication
\begin{prooftree}
\AxiomC{$\Gamma \seq \Delta, A$}
\AxiomC{$B, \Gamma \seq \Delta$}
\RightLabel{$\supset_s L$}
\BinaryInfC{$A \supset_s B, \Gamma \seq \Delta$}
 \DisplayProof
    \qquad
\AxiomC{$A, \Gamma \seq \Delta, B$}
\RightLabel{$\supset_s R$}
\UnaryInfC{$\Gamma \seq \Delta, A \supset_s B$}
\end{prooftree}

% Intuitionistic implication
\begin{prooftree}
\AxiomC{$\Box_s(A \supset_s B), \Gamma \seq \Delta$}
\RightLabel{$\supset_i L$}
\UnaryInfC{$A \supset_i B, \Gamma \seq \Delta$}
 \DisplayProof
    \qquad
\AxiomC{$\Gamma \seq \Delta, \Box_s(A \supset_s B)$}
\RightLabel{$\supset_i R$}
\UnaryInfC{$\Gamma \seq \Delta, A \supset_i B$}
\end{prooftree}

{\sc Modal Rules}

% Modal rules
\begin{prooftree}
\AxiomC{$A, \Box_s A, \Gamma \seq \Delta$}
\RightLabel{$\Box_s L$}
\UnaryInfC{$\Box_s A, \Gamma \seq \Delta$}
 \DisplayProof
    \qquad
\AxiomC{$\Box_s \Gamma \seq \Diamond_s \Delta, A$}
\RightLabel{$\Box_s R$}
\UnaryInfC{$\Gamma', \Box_s \Gamma \seq \Diamond_s \Delta, \Delta', \Box_s A$}
\end{prooftree}

{\sc Structural Rules}

\begin{prooftree}
\AxiomC{}
\RightLabel{Ax}
\UnaryInfC{$p_s, \Gamma \seq \Delta, p_s$}
 \DisplayProof
    \qquad
\AxiomC{}
\RightLabel{$\bot L$}
\UnaryInfC{$\bot, \Gamma \seq \Delta$}
\end{prooftree}

% Cut
\begin{prooftree}
\AxiomC{$\Gamma \seq \Delta, A$}
\AxiomC{$A, \Gamma \seq \Delta$}
\RightLabel{$\cut$}
\BinaryInfC{$\Gamma \seq \Delta$}
\end{prooftree}

% Structural rules for propositional variables
\begin{prooftree}
\AxiomC{$\Box_s p_s, \Gamma \seq \Delta$}
\RightLabel{$p_i \;L$}
\UnaryInfC{$p_i, \Gamma \seq \Delta$}
 \DisplayProof
    \qquad
\AxiomC{$\Gamma \seq \Delta, \Box_s p_s$}
\RightLabel{$p_i \;R$}
\UnaryInfC{$\Gamma \seq \Delta, p_i$}
\end{prooftree}

\caption{The Gentzen calculus $\mathsf{G_{J \sqcup \Sf}}$. In the rules $p_i \;L$ and $p_i \;R$, $p$ is atomic.}\label{fig:sr}
\end{figure}

\subsection{Translations between logics}

We finish this section with some considerations between ecumenism and translations between logics.

Ecumenical systems cannot be conflated with translations between logics \cite{Pereira2024-PERTAP-7}, but translations are undeniably an important tool for ecumenism. Of particular importance are results showing how different translations relate to one another. Ferreira and Oliva study in \cite{Ferreira2012-FEROTR-12} relations between those of classical into intuitionistic logic, defining an ordering of simplifications in which Kuroda and Krivine's translations are shown to be minimal elements. A similar study is conducted in \cite{ferreira2025varioustranslationsclassicalintuitionistic} with respect to classical, intuitionistic and linear logic, which introduces the notions of simplification from ``inside" and from ``outside" to analyse how different minimal translations can be reached.

While studies of particular translations have immediate applications in ecumenism, results of a more general nature are important for the investigation of its possibilities and limitations. General definitions of translations, as well as a survey of their historical development, can be found in \cite{Carniellia78d209f-c71f-358e-b0b8-3ac5f029707b,Feitosa2001-FEICT}. Despite their abstract nature, some of those results also have immediate ecumenical applications.  A rather surprising result by Pereira and Haeusler \cite{PereiraHermann} shows that, given two logics $L_1$ and $L_2$ and any intermediate logic $L_3$ between them, any translation $F$ of $L_1$ into $L_2$ is also a translation of $L_1$ into $L_3$, but $F$ cannot be a translation $L_2$ into $L_3$. This implies that specific adaptations are necessary for ecumenical systems interpreting three logics in which one of them stand between the other two. Another useful result is that of Rasga and Sernadas \cite{Rasga_Sernadas_2025}, which shows a general way of obtaining ecumenical systems whenever a conservative relation of a logic into another is available.

\section{An ecumenical theorem prover}
%\todo{Check this section}
We conclude this paper by presenting $\tool$\footnote{In ancient Greece, the term oecumene (UK), ecumene (US) or %?????????
oikoum\'{e}n\={e} (GR) denotes the known, inhabited, or habitable world.}, an ecumenical theorem prover available at \url{https://depot.lipn.univ-paris13.fr/provers/oikumene}
.

$\tool$ is a \href{https://maude.cs.illinois.edu/}{Maude}-based
 theorem prover  currently supporting the propositional fragment of the sequent systems $\LE$ and $\LCE$. Being based onrewriting logic~\cite{DBLP:journals/jlp/Meseguer12}, it is easily extensible to other systems and to the first-order case, a task that we plan to pursue in the near future.

The implementation and analysis of sequent systems in rewriting logic are extensively discussed in~\cite{DBLP:journals/jlap/OlartePR23}, where Olarte, Pimentel, and Rocha show how a proof search procedure can be implemented using rewrite rules that transform the conclusion of a sequent into its premises, as in a standard proof search procedure. For instance, the left and right rules for conjunction in the system LE are specified as follows:

\begin{lstlisting}
rl [andL] : A and B , Gamma |- C => 
            A, B , Gamma |- C .
rl [andR] : Gamma |- A and B => 
            (Gamma |- A) || (Gamma |- B) .
\end{lstlisting}

Note that the conclusion is written on the left-hand side of the rule (before the \texttt{=>} symbol), while the premises, separated by the symbol (\texttt{||}), appear on the right-hand side (after the \texttt{=>} symbol).

\begin{figure}
\begin{tabular}{ccc}
\resizebox{.44\textwidth}{!}{\includegraphics{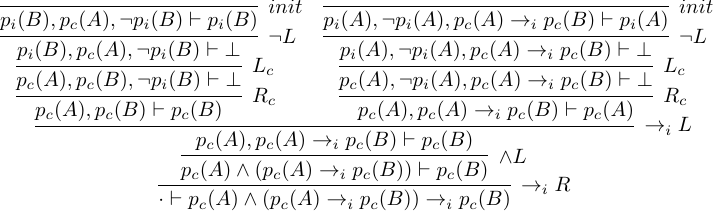}}
&\qquad&
\resizebox{.44\textwidth}{!}{\includegraphics{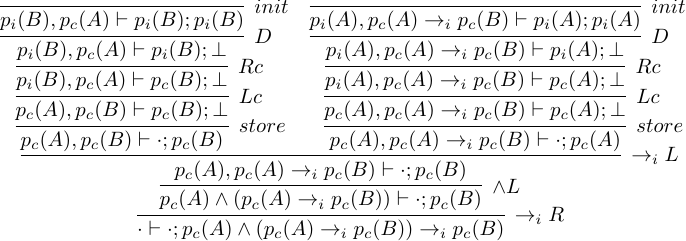}}
\end{tabular}
\caption{Output of \tool~with the proof of $(A_c \wedge (A_c \to_i B_c)) \to_i B_c$ in the system LE and LCE.\label{fig:output}}
\end{figure}

Using this specification, it is possible to search for a proof of a given sequent in Maude, as in the following example:

\begin{lstlisting}
Maude> search [1] pc('a) and pc('b) |- pc('b) and pc('a) =>* proved .

Solution 1 (state 43)
states: 44 rewrites: 83 in 0ms cpu (0ms real) (83501 rewrites/second)
\end{lstlisting}

To avoid interacting directly with Maude, \tool\ offers a minimalist Python interface that takes a formula as input, attempts to prove it, and generates a LaTeX proof tree as output. Below are the commands needed to prove modus ponens in the two systems; the resulting output is shown in Figure~\ref{fig:output}.

\begin{lstlisting}
python oikoumene.py --system LE  "(pc('A) and (pc('A)  ->i pc('B))) ->i pc('B)" 
python oikoumene.py --system LCE "(pc('A) and (pc('A)  ->i pc('B))) ->i pc('B)" 
\end{lstlisting}

We plan, in the near future, build a user-friendly web-based version of $\tool$.

\section*{Acknowledgements} 
The authors would like to thank Luiz Carlos Pereira for his extreme kindness, generosity, friendship, mentorship and endless source of inspiration. It is both a pleasure and an honour to share so many wonderful moments with him and to take part in this celebration!

%\newpage
\bibliographystyle{plain}
\bibliography{references}

\end{document}